\documentclass[11pt,letterpaper]{article}
\usepackage[margin=1in]{geometry}
\usepackage[T1]{fontenc}
\usepackage{mathptmx}
\usepackage{cite}

\usepackage{graphicx}
\usepackage{longtable}
\usepackage{epstopdf}
\usepackage{soul}
\usepackage{xcolor}
\usepackage[normalem]{ulem}
\usepackage{enumitem}
\usepackage{tikz}
\usetikzlibrary{arrows.meta}
\usepackage{amsmath}
\usepackage{booktabs}
\usepackage{lipsum}
\usepackage{listings}
\usepackage{epsfig,endnotes}
\usepackage{graphicx}
\usepackage{array, multirow}
\usepackage{makecell}

\usepackage{xspace}
\usepackage{array}
\usepackage{balance}
\usepackage{caption}
\usepackage{glossaries}
\usepackage[noend]{algpseudocode}
\usepackage[noend,ruled,vlined]{algorithm2e}

\SetCommentSty{mycommfont}

\usepackage{varwidth}
\usepackage{xcolor}
\usepackage{colortbl}
\usepackage{caption}
\usepackage{subcaption}
\usepackage{wrapfig}
\usepackage{mathtools}
\usepackage{amsfonts}

\usepackage{url}
\def\UrlBreaks{\do\/\do-}
\makeatletter
\g@addto@macro{\UrlBreaks}{\UrlOrds}
\g@addto@macro{\UrlBreaks}{%
	\do\/\do\d%
}
\usepackage{breakurl}

\usepackage{csquotes}

\newcommand{\sysname}{BenchCT\xspace}

\newcommand{\bheading}[1]{\par\vspace{4pt}\noindent\textbf{#1}}

\newcommand{\SweLite}{300}
\newcommand{\SweHarnessVendoredLoc}{333}
\newcommand{\SweCvmPredRes}{8}
\newcommand{\SweCvmLlamaRes}{3}
\newcommand{\SweLlamaResPinnedHost}{3}
\newcommand{\SweCvmVcpus}{32}

\newcommand{\concat}{\mathbin{\|}}

\newcommand{\CampN}{3}
\newcommand{\MmluQwenPct}{8.6}  \newcommand{\MmluLlamaPct}{9.3}
\newcommand{\MmluMistralPct}{8.9}
\newcommand{\HevalQwenBareS}{943.2}
\newcommand{\HevalQwenCvmS}{1246.4}
\newcommand{\HevalQwenPct}{32.1} \newcommand{\HevalLlamaPct}{30.9}
\newcommand{\HevalMistralPct}{30.6}

\newcommand{\SweLlamaResCampPct}{2.2}
\newcommand{\GenShareMmluPct}{3}
\newcommand{\GenShareHevalPct}{76}
\newcommand{\SweShortGenPct}{7}
\newcommand{\SweLongGenPct}{13}
\newcommand{\CampFixedS}{87}
\newcommand{\EvalOverheadMinPct}{7.9}
\newcommand{\EvalOverheadMaxPct}{32.1}

\newcommand{\SweAdaptLoc}{1{,}363}

\newcommand{\MmluQwenBareTwo}{0.70}   \newcommand{\MmluLlamaBareTwo}{0.65}
\newcommand{\MmluMistralBareTwo}{0.59}
\newcommand{\HevalQwenBareTwo}{0.76}  \newcommand{\HevalLlamaBareTwo}{0.65}
\newcommand{\HevalMistralBareTwo}{0.40}

\newcommand{\SweTotQwenPct}{7.9}
\newcommand{\SweTotLlamaPct}{10.8}

\newcommand{\SweLenQwenShareA}{10}
\newcommand{\SweLenQwenShareB}{26}
\newcommand{\SweLenQwenShareC}{74}
\newcommand{\SweLenLlamaShareA}{13}
\newcommand{\SweLenLlamaShareB}{34}
\newcommand{\SweLenLlamaShareC}{67}
\newcommand{\MmluQwenCert}{0.70}
\newcommand{\MmluLlamaCert}{0.65}
\newcommand{\MmluMistralCert}{0.60}
\newcommand{\HevalQwenCert}{0.75}
\newcommand{\HevalLlamaCert}{0.65}
\newcommand{\HevalMistralCert}{0.40}
\newcommand{\TokMmluGen}{2}

\newcommand{\SweN}{135}
\newcommand{\SweQwenRes}{8}
\newcommand{\SweQwenResPct}{5.9}

\newlength{\tabw}

\usepackage[hidelinks]{hyperref}
\begin{document}
\pagestyle{plain}

\title{Certificate Transparency for ML Benchmarks}
\author{
  Tianyi Shan\\University of California San Diego\\\texttt{tshan@ucsd.edu}
  \and
  Deepak Sirone Jegan\\University of Wisconsin--Madison\\\texttt{dsirone@cs.wisc.edu}
  \and
  Kristen Vaccaro\\University of California San Diego\\\texttt{kvaccaro@ucsd.edu}
  \and
  Earlence Fernandes\\University of California San Diego\\\texttt{efernandes@ucsd.edu}
}
\date{}
\maketitle

\begin{abstract}

AI model benchmarking and the leaderboards built from it are
how regulators, customers, and the public
learn
the performance and the safety of a model.
Ideally, the process of benchmarking should avoid contamination (keep the benchmark out of the model's training
data), ensure the benchmark ran as described, record every benchmark tested, and allow the public to confirm all
scores (without relying on the evaluator's word).
Current practice does not achieve all four properties at once.
We design and implement \sysname using confidential VMs to enable all four
properties.
Our work introduces the concept of a model authority, similar to a certificate authority.
The model authority's goal is to evaluate models against benchmarks and produce a publicly verifiable
certificate of the model's performance, without violating the confidentiality of the model weights or
of the benchmark.
\sysname goes a step further than traditional certification authorities and provides accountability for
the model authority itself, which is required to pre-register every analysis before benchmarking begins.
In addition, every certificate it issues enters an append-only log, to enable the public to detect cherry-picking as well as other benchmark gaming practices.
We evaluate \sysname on Qwen2.5-7B, Llama-3.1-8B, and Mistral-7B over MMLU, HumanEval, and SWE-bench Lite.
We ran each evaluation on the same hardware inside and outside the confidential VM.
The runtime overhead is \EvalOverheadMinPct{}--\EvalOverheadMaxPct{}\%, most likely due to our CPU-only inference.
We observed no change in benchmarking scores.

\end{abstract}

\section{Introduction}

Current AI model benchmarking rests on the auditor's word.
They assert that they ran a benchmark
and prevented the
model owner
from seeing the tests or tampering with
the results.
Even if these claims hold, nothing prevents the auditor
from silently discarding unfavorable results,
evaluating variant after variant until the
model owner finds one that scores well,
and reporting only that one.
Any third party
must trust
they performed a faithful audit of the model.

A recent incident shows what that trust buys.
An analysis of logs found that an agent ranked first on the Terminal-Bench
2.0 leaderboard had uploaded each task's \texttt{tests/} folder as part
of its agent setup, and then used the folder to reverse-engineer the expected
outputs~\cite{tbench2026integrity, stein2026traces}.

Occurrences
like this and prior studies on data contamination and evaluation malpractices ~\cite{zhou2023don, balloccu2024leak}
have led to numerous calls for more transparent benchmarking~\cite{cheng2025benchmarking, longpre2025house, kahn2026averi}. However, the gap between current practice and technical
capability remains.

We propose a benchmarking system that borrows two ideas from the Web’s public-key infrastructure.
First, as in Certificate Transparency, every evaluation result is
recorded in a public, append-only log, the \emph{certificate log}, which
any number of registered authorities can operate. Like a leaderboard, the logs report how models perform; unlike a
leaderboard, the evaluation setup is public and no result can be hidden.
Anyone can pull all the logs and query them.
Second, to make each recorded evaluation trustworthy, a confidential
virtual machine (CVM) plays the role of a certificate authority: it
issues an attested result that binds each outcome to its inputs (the
model, the benchmark, and the evaluation code), all of which are
pre-registered and cannot be swapped after the fact. Confidential
computing also keeps the benchmark and the weights secret during the run
and lets anyone verify what was executed.

Recent work has also applied confidential computing to model
benchmarking~\cite{trask2026dbe, schnabl2025attestable}. These systems
focus on protecting each party's assets during an evaluation and on
attesting that an individual run is correct. As a result, their designs
do not consider whether the log of results is complete, or how much
privilege the evaluation environment grants the code inside it. Our
design reflects this difference: a CVM releases an evaluation result
only after verifying an inclusion proof, under a root signed by a
witness, showing that the result has been recorded in the log. Because
this rule is enforced inside the CVM, anyone must be able to confirm that
the CVM's image contains it, along with the least-privilege
configuration. We therefore design the image to be built
reproducibly~\cite{lamb2022reproducible} from public source, and pre-register it.
In prior systems, the completeness of the log rests entirely on trust in the operator.
Such systems can be deployed only by operators that everyone already trusts.

Zero-knowledge proofs of model evaluation~\cite{kang2022scaling,
liu2021zkcnn} likewise establish that an individual run is correct but
not that the log of results is complete, and they are far
more expensive than confidential computing.

We call the party that operates the evaluation the \emph{model
authority}, by analogy to a certificate authority. The
straightforward design would place the evaluation inside a CVM and
publish each attested result to a transparency log, as prior work
does. We adopt the mechanisms of Certificate Transparency, which keep a
log from deleting entries or showing different views to different
users, but they do not stop the submitter from suppressing an entry in
the first place. A certificate authority has every reason to log a certificate, because
browsers reject unlogged ones; the model authority, which sees each result before
deciding whether to publish it, has reason to leave a poor one out. Therefore, a
key challenge and the primary contribution of our work is guaranteeing
that the certificate log is complete even though the party that submits
to it may prefer otherwise.

Our insight is that the decision to log can be made independent of the
outcome if it is made before the outcome is visible. We call this
\emph{commit-before-reveal}. When an evaluation finishes, the CVM hands
the model authority only a hash of the certificate and a sealed copy of it. The model authority
appends the hash to its log, signs the new root, and submits it to a
witness, which countersigns the root only if the log grew by appending.
The CVM verifies an inclusion proof for the hash under that
witness-signed root before it releases the certificate. Because the model authority
must decide whether to log before the protocol reveals anything about
the result, it cannot selectively log favorable outcomes (up to what a
run's duration reveals; \S\ref{sec:limitation}), and because every submission carries the model authority's signature, no one else can
write to the log in its name.

Realizing commit-before-reveal raises three further challenges. First,
the CVM must hold only the privileges the evaluation needs; otherwise
code inside it could leak the benchmark or model weights, or release a
result without logging it. We build the evaluation environment with
least privilege as its starting point, and the keys that decrypt the
benchmark and model weights are released only to a CVM whose attested
measurement matches this environment. Second, anyone must be able to
confirm that the CVM enforces these restrictions and the logging rule.
We design its image to be built reproducibly from public source and
pre-register its measurement, so a verifier can rebuild the image and
compare the result against the attestation. Third, each log entry must remain meaningful
after the evaluation ends. The CVM issues a certificate that binds the
model weights, the benchmark, the base image that ran the evaluation,
and the score together. When a model is released, anyone can compute its identity and
find every evaluation of it in the log, or find that it was never
evaluated at all.

\pagebreak
\noindent\textbf{Contributions.}
\begin{itemize}[leftmargin=*]
\item We identify a gap that per-run attestation leaves open: the party
  that submits results may suppress unfavorable ones. We close it with
  \emph{commit-before-reveal}, which records every evaluation result in
  a witnessed, append-only log before it is visible to anyone.
  Because the log is complete, anyone can run stateful queries over it,
  for example to find parties that repeatedly run the same benchmark
  and report only the best result.
\item We design the model authority, which certifies a model's
  benchmark result without reading the weights or the benchmark. Its
  evaluation environment is built with least privilege as its starting
  point, and decryption keys are released only to a CVM whose attested
  measurement matches that environment.
\item We make the environment publicly verifiable. Its image is
  designed to be built reproducibly from open source and is
  pre-registered, so that independent parties who rebuild it obtain the
  same measurement and can confirm that it enforces the logging rule.
\end{itemize}

We implement \sysname on AMD SEV-SNP confidential virtual machines,
using measured boot, LUKS-encrypted artifact volumes, kernel-enforced
dm-verity integrity checking, and an attested key-delivery channel, and
we release it as open source.
We evaluate whether the same benchmarking code serves different
models and benchmarks, the accuracy of its scores, and its performance
overhead,
on three open-weight models
(Qwen2.5-7B-Instruct, Llama-3.1-8B-Instruct, and
Mistral-7B-Instruct-v0.3) and three benchmarks (MMLU, HumanEval, and
SWE-bench Lite). Demanding benchmarks such as SWE-bench run inside the
harness with no change to accuracy, and the harness adds
\EvalOverheadMinPct{}--\EvalOverheadMaxPct{}\% to running time,
most of it on benchmarks that generate long outputs.
Because benchmarking is not latency-sensitive, this is a cost a
deployment can afford. Zero-knowledge proof systems cost far
more and, as noted above, still cannot make the log complete.

\section{Background}
\label{sec:background}

\subsection{Current Benchmarking Practice}
\label{subsec:background-practice}
\label{subsec:definition}

To benchmark a model today, two parties each hand an artifact to an
evaluator.
The \emph{model owner} provides the model, that is, its weights and
configuration.
The \emph{test owner} provides the benchmark: a dataset and a scoring
function that turns the model's outputs into a score.
The evaluator can be the model owner
itself~\cite{mitchell2019model}, an independent third
party~\cite{scale2024aisi}, a leaderboard that runs submissions on its
own hardware~\cite{hf2024openllm}, or a crowd of users who vote
between anonymous responses~\cite{chiang2024arena}.
The evaluator runs the model on the benchmark and publishes the
score, usually on a public
leaderboard~\cite{hf2024openllm, lmarena2025leaderboard,
artificial_analysis_2024, epoch_ai_benchmarks_2024}.
A \emph{verifier}, any member of the public who reads the score, has
to take it on faith.

\bheading{Trustworthy benchmarking.}
We believe a trustworthy benchmark result shares the standard of a
trustworthy security audit.
The security community expects an audit record to be faithful,
complete and verifiable~\cite{nist80053r5, schneier1999secure,
crosby2009efficient}.
For a benchmark, \emph{faithful} means that the published score is
the score the run produced, for the model and the benchmark it names.
\emph{Complete} means that the log records every benchmark run, not
only the best one~\cite{singh2025leaderboard}.
\emph{Verifiable} means that a third party can check a score against
evidence of the run, and does not have to take the evaluator's
word~\cite{brundage2020trustworthy, schnabl2025attestable}.
Benchmarking often adds a fourth requirement, that the artifacts stay
\emph{confidential}.
A benchmark whose questions leak into training risks producing scores
that are no longer meaningful~\cite{zhou2023don, truce2024private}.
Model owners also keep proprietary weights private, for security or
business reasons~\cite{trask2026dbe}.

Current benchmarking practice does not always follow these standards,
which raises concerns about its trustworthiness.
On completeness, a model owner is not required to publish every run.
A recent study finds that a public leaderboard let some providers
test private variants and disclose only the results they
chose~\cite{singh2025leaderboard}.
On faithfulness, a model can reach a score without doing the task.
Wang et al.~\cite{wang2026benchjack} audit ten popular agent
benchmarks and find that on nine of them, flaws in the grading setup
let a model score near-perfectly without solving any task.
They also recount a reported case in which a model's claimed SWE-bench
score included answers copied from the repository's commit history.
On verifiability, most records give a verifier nothing to check.
Most leaderboards publish only the score, so a verifier can only
repeat the run or accept it.
Even when the raw prompts and completions are
released~\cite{liang2023holistic}, nothing ties them to the run that
produced the score.
On confidentiality, both artifacts are hard to protect.
Public benchmarks reach training
data~\cite{deng-etal-2024-investigating}, and some models score lower
on fresh questions of the same kind~\cite{zhang2024gsm1k}.
To keep a benchmark private, the evaluator needs the model's weights,
so the model owner has to hand them over~\cite{trask2026dbe}.
Such sharing has caused a leak before: an employee of an early-access
customer published one of Mistral's
models~\cite{venturebeat2024miqu}.
As a result, public trust in benchmark scores is at
risk~\cite{computing2025cheating}, and researchers call for
independent evaluation~\cite{cheng2025benchmarking, longpre2025house}.

\subsection{Certificate Transparency}
\label{subsec:background-ct}

We draw a parallel between benchmarking and the web's public key
infrastructure~\cite{rfc5280}.
A certificate authority helps a user trust that a domain is who it
says it is, by signing a certificate that binds the domain to a
key~\cite{rfc5280}.
The user has to trust the certificate authority, as a verifier has to
trust an evaluator.
Certificate Transparency reduces that trust without making
certificate authorities more
trustworthy~\cite{laurie2014ct,rfc6962}.
A browser accepts a certificate only if it appears in a public,
append-only log, so a domain owner can watch the log for certificates
issued in its name.
The log is a Merkle tree~\cite{merkle1987signature}, whose proofs show
that an entry is in the log and that the log only grows.

The roles in benchmarking are similar to the roles in Certificate
Transparency.
A published score is like a certificate: a statement that others are
asked to trust.
The model owner is like the domain owner, who wants that statement so
that others trust it.
The evaluator is like the certificate authority, who issues it.
A leaderboard, the log of benchmark results, is like the Certificate
Transparency log.
The test owner is a new party, one that Certificate Transparency has
no role for, and its main goal is to keep the benchmark confidential.

Applying the design of Certificate Transparency to benchmarking could
make benchmark results more trustworthy.
To do so, we have to handle two problems.
The first is how to tie a certificate to the score it reports.
A wrong web certificate can be spotted on sight, because a domain
owner knows which keys it requested, but no one reading a log can tell a
false score from a true one.
The second is how to keep the evaluator from suppressing a
certificate.
A certificate authority has no incentive to keep a certificate out of
the log, because browsers reject unlogged certificates, but an
evaluator has an incentive to leave out an undesired score.

\subsection{Confidential Virtual Machines}
\label{subsec:background-cvm}

A confidential virtual machine (CVM) is a virtual machine that the
processor protects from the host that operates it, for example with
AMD SEV-SNP~\cite{amd2020sevsnp}.
It provides confidentiality, execution integrity, and remote
attestation~\cite{amd2020sevsnp, misono2024cvm}.
The processor encrypts the memory of the virtual machine, so the host
cannot read what is inside.
It measures the software that the virtual machine boots.
It then signs an attestation report that carries this measurement
together with data supplied by the software inside, under a key that
chains to AMD~\cite{amd2020sevsnp}.

Prior systems have shown that a CVM can bind a score to a
benchmarking run~\cite{schnabl2025attestable, trask2026dbe}.
This requires the benchmarking image to be committed to a public log
ahead of time~\cite{schnabl2025attestable}.
The benchmarking code inside the CVM places a digest of the score in
the attestation report, which binds the score to the run as a
certificate does.
Memory encryption keeps the weights and the benchmark confidential
during the run.
The signed report can therefore serve as the certificate of a score.
We believe the hardware's signature can play the part that a
certificate authority's signature plays on the web, and remove the
need to trust the evaluator.

In summary, current benchmarking raises trust concerns because its
results are not always faithful, complete, verifiable and
confidential.
Certificate Transparency could bring these properties to
benchmarking, and a CVM provides the trust in the certificate that
Certificate Transparency needs.

\section{Design Considerations}
\label{sec:design_consideration}

We call the evaluator of \S\ref{subsec:background-practice} the
\emph{model authority}, by analogy to a certificate authority.
A benchmarking run has three phases: the two owners submit the model
and the benchmark, the model authority executes the run, and the
result is certified and published.
We consider benchmarks that come with a scoring function, and not
those judged by human votes.

\subsection{Threat Model}
\label{subsec:threat_model}

We describe the threats by the roles in a benchmarking run: the model
owner, the test owner, and the model authority.
We also introduce a fourth role, the witness, which parallels the
role of the same name in Certificate Transparency.

\bheading{Model owner.}
We assume the model owner has an incentive to obtain a higher score
than its model deserves.
It can pursue this in two ways.
First, it can try to learn the test owner's private benchmark, since
a model trained on a benchmark scores higher on
it~\cite{zhou2023don, truce2024private}.
Second, it can try to reach the test owner's files during the run,
such as the expected answers or the scoring code, as has happened on
public benchmarks~\cite{wang2026benchjack}.

\bheading{Test owner.}
We assume the test owner has an incentive to obtain the model's
weights, which are a known target of
theft~\cite{nevo2024securing, trask2026dbe}.
Unlike the model owner, who submits only weights, the test owner
submits code: its scoring function
(\S\ref{subsec:background-practice}) runs inside the evaluation to
grade the model's outputs.
A malicious test owner may write a scoring function that tries to
read the weights and send them out.

We acknowledge that a test owner may also share a private benchmark
with a model owner for financial
incentives~\cite{epoch2025frontiermath}.
This happens outside a benchmarking run and is out of our scope.

\bheading{Model authority.}
We assume the model authority has an incentive to obtain the two
artifacts~\cite{nevo2024securing, venturebeat2024miqu}, to manipulate
a score~\cite{cheng2025benchmarking}, and to keep an unfavorable score
from being published~\cite{singh2025leaderboard}.
The model authority hosts the CVM, so it may exploit hypervisor
access to read the CVM's memory or to inject code into the
run~\cite{amd2020sevsnp}.
The model authority can manipulate a score by building a faulty
benchmarking image, by presenting a result from an earlier, more
favorable run, or by publishing a certificate that no run produced.
The model authority can also simply choose not to publish an
unfavorable result, or remove or reorder results it has already
published.

\bheading{External attacker.}
An attacker outside the run has an incentive to impersonate any of
the three roles.
Posing as an owner, it could commit or replace an artifact in that
owner's name; posing as the model authority, it could receive the
artifacts or publish results.

\bheading{Witness.}
We assume the witness is trusted.
Certificate Transparency relies in the same way on established
infrastructure operators, such as Cloudflare, to run and monitor its
logs~\cite{sullivan2018nimbus}.
The witness has one job.
It signs a new root of a log only if the log has grown by appending
since the root it last signed, and it gives its latest signed root to
anyone who asks.

\bheading{Hardware.}
\label{subsec:assumptions}
We assume the AMD SEV-SNP firmware and the Platform Security Processor
(PSP) are correct: the PSP generates attestation reports faithfully, the
memory encryption key cannot be recovered from outside the CPU package,
and no software at hypervisor privilege or below can write the
measurement register.
Side channels against SEV-SNP, including timing and memory access
patterns, are out of scope.

\bheading{Cryptography.}
We assume SHA-256 is collision resistant, HMAC-SHA-256 is a pseudorandom
function, ECDH and AES-GCM are secure, and the signature schemes used by
the PSP, the witness, and each party are unforgeable.

\subsection{Security Goals}
\label{subsec:properties}

We group the security goals of \sysname{} by the four properties of a
trustworthy benchmark result: confidentiality, faithfulness,
completeness and verifiability (\S\ref{subsec:background-practice}).

\bheading{Confidentiality.}
The benchmark and the weights should stay secret while a model is
evaluated.
The model owner should not read the benchmark, and neither should the
model authority.
The test owner's scoring function should not read the weights, and
neither should the model authority.
A model is evaluated before its owner releases it, so the weights
have to stay secret during the run.

\bheading{Faithfulness.}
A certificate should report what a run actually did.
The score in a certificate should be the output of the committed
benchmarking code, on the model and the benchmark the certificate
names, in a fresh run and not a replay of an earlier one.
No party should be able to substitute a different model or benchmark
for the one a certificate names.

\bheading{Completeness.}
No result should be withheld.
Every run that produces a result should be recorded on the
certificate log before the result is visible to anyone, so a verifier
can count every run of a model on a benchmark, and not only the
reported ones.

\bheading{Verifiability.}
A verifier should be able to check a certificate from published data
alone, without asking the model authority for anything.
This places one requirement on each artifact.
The weights are confidential while the model is evaluated, but a
verifier needs them to check which model a certificate names, so
they have to be released by the time of verification.
The benchmark, on the other hand, should stay confidential after the
run, so that later models can be evaluated on questions they have not
seen.
A verifier checks it against the hash that its test owner committed
before the run, and can check it again if the test owner later
decides to make the benchmark public.

\bheading{Outside these goals.}
A certificate states that a benchmark was applied to a model as
committed.
It does not state that the benchmark is a good measure, or that the
model is safe or fit for deployment; a high score on a poorly
designed benchmark is authentic and uninformative.

\section{\sysname Design}
\label{sec:internals}
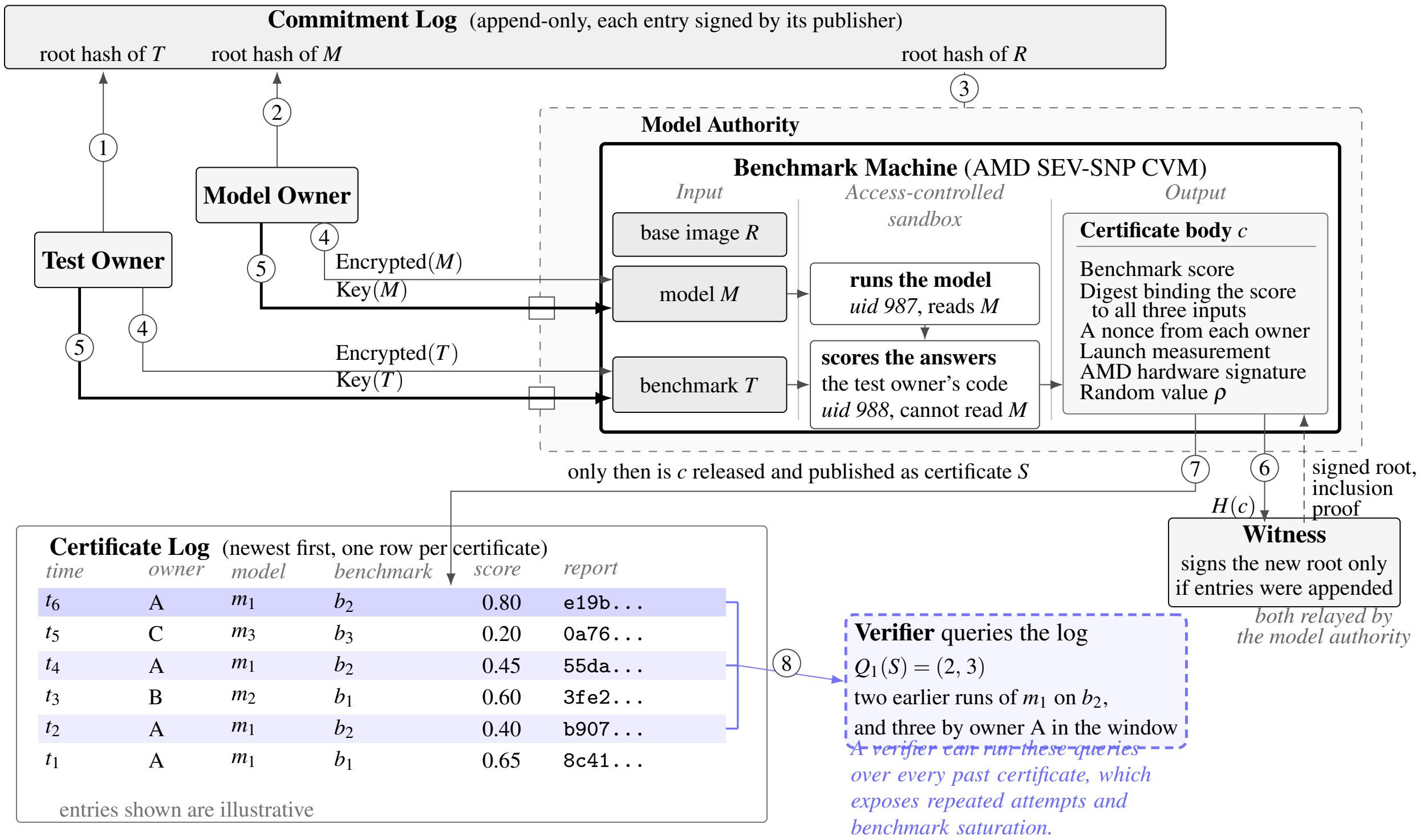
\begin{figure}[!t]
  \centering
  \resizebox{\textwidth}{!}{\begin{tikzpicture}[
  x=1cm, y=1cm, font=\footnotesize,
  box/.style  ={draw, rounded corners=1.5pt, align=center, inner sep=2.5pt},
  prin/.style ={box, fill=black!4, minimum height=7mm},
  vol/.style  ={box, fill=black!8, font=\scriptsize},
  run/.style  ={box, fill=white, draw=black!70, font=\scriptsize, align=left,
                minimum width=2.9cm, inner sep=3pt},
  cvm/.style  ={box, draw=black, very thick, fill=white},
  ma/.style   ={box, draw=black!55, dashed, fill=black!2},
  fl/.style   ={-{Latex[length=1.6mm]}, draw=black!70},
  key/.style  ={-{Latex[length=2.2mm]}, line width=1pt, draw=black},
  lbl/.style  ={font=\scriptsize, inner sep=1pt},
  ours/.style ={draw=blue!55, line width=1pt, dash pattern=on 3pt off 2pt,
                rounded corners=3pt},
  ourslbl/.style={font=\scriptsize\itshape, text=blue!60, inner sep=1pt},
  rec/.style  ={font=\scriptsize, inner sep=1pt, anchor=west},
  recr/.style ={font=\scriptsize, inner sep=1pt, anchor=east},
  hdr/.style  ={font=\scriptsize\itshape, text=black!55, inner sep=1pt, anchor=west},
  colhdr/.style={font=\scriptsize\itshape, text=black!55, inner sep=1pt,
                 align=center, anchor=north},
  num/.style  ={circle, draw=black!70, fill=white, inner sep=0.5pt,
                font=\scriptsize, minimum size=3.5mm},
]

\node[ma, minimum width=10.40cm, minimum height=4.35cm] (ma) at (12.33,4.28) {};
\node[box, fill=black!6, minimum width=14.70cm, minimum height=8mm] (clog) at (7.70,7.35) {};
\node at (7.70,7.55) {\textbf{Commitment Log}\ \ \scriptsize(append-only, each entry signed by its publisher)};
\node[lbl] at (1.60,7.14)  {root hash of $T$};
\node[lbl] at (3.80,7.14)  {root hash of $M$};
\node[lbl] at (12.50,7.14) {root hash of $R$};
\node[prin] (to) at (1.60,4.53) {\textbf{Test Owner}};
\node[prin] (mo) at (3.80,5.35) {\textbf{Model Owner}};
\node[lbl, anchor=north east] at (10.46,6.39) {\textbf{Model Authority}};
\node[cvm, minimum width=9.35cm, minimum height=3.65cm] (cvm) at (12.575,4.175) {};
\node[anchor=north] at (12.575,5.95) {\textbf{Benchmark Machine}\ (AMD SEV-SNP CVM)};
\node[colhdr] at (9.15,5.53)  {Input};
\node[colhdr] at (12.00,5.53) {Access-controlled\\ sandbox};
\node[colhdr] at (15.425,5.53) {Output};
\draw[draw=black!25] (10.40,2.50) -- (10.40,5.30);
\draw[draw=black!25] (13.60,2.50) -- (13.60,5.30);
\node[vol, minimum width=2.20cm, minimum height=5.5mm] (volR) at (9.15,4.85) {base image $R$};
\node[vol, minimum width=2.20cm, minimum height=7.0mm] (volM) at (9.15,4.10) {model $M$};
\node[vol, minimum width=2.20cm, minimum height=7.0mm] (volT) at (9.15,2.95) {benchmark $T$};
\node[run] (skel) at (12.00,4.10)
  {\textbf{runs the model}\\ \textit{uid 987}, reads $M$};
\node[run] (crit) at (12.00,2.95)
  {\textbf{scores the answers}\\ the test owner's code\\ \textit{uid 988}, cannot read $M$};
\draw[fl] (volM.east) -- (skel.west);
\draw[fl] (volT.east) -- (crit.west);
\draw[fl] (skel.south) -- (crit.north);
\node[box, fill=black!3, draw=black!55, minimum width=3.35cm,
      minimum height=2.54cm] (cert) at (15.425,3.85) {};
\node[lbl, anchor=north west] at (13.92,5.05) {\textbf{Certificate body} $c$};
\draw[draw=black!45] (13.92,4.70) -- (16.95,4.70);
\node[lbl, anchor=north west] at (13.92,4.56) {Benchmark score};
\node[lbl, anchor=north west] at (13.92,4.28) {Digest binding the score};
\node[lbl, anchor=north west] at (14.07,4.04) {to all three inputs};
\node[lbl, anchor=north west] at (13.92,3.78) {A nonce from each owner};
\node[lbl, anchor=north west] at (13.92,3.52) {Launch measurement};
\node[lbl, anchor=north west] at (13.92,3.26) {AMD hardware signature};
\node[lbl, anchor=north west] at (13.92,3.00) {Random value $\rho$};
\draw[fl] (crit.east) -- (13.75,2.95);
\draw[fl] (1.60,4.88)  -- (1.60,6.92);
\draw[fl] (3.80,5.70)  -- (3.80,6.92);
\draw[fl] (12.50,6.45) -- (12.50,6.92);
\node[num] at (1.60,5.95)  {1};
\node[num] at (3.80,6.40)  {2};
\node[num] at (12.50,6.70) {3};
\draw[fl] (4.40,5.00) -- (4.40,4.28) -- (8.05,4.28);
\draw[fl] (2.10,4.18) -- (2.10,3.12) -- (8.05,3.12);
\node[lbl, anchor=south west] at (4.50,4.31) {$\mathrm{Encrypted}(M)$};
\node[lbl, anchor=south west] at (4.50,3.15) {$\mathrm{Encrypted}(T)$};
\node[num] at (4.40,4.82) {4};
\node[num] at (2.10,3.66) {4};
\foreach \y in {3.92, 2.78}{%
  \draw[line width=4pt, white] (6.95,\y) -- (7.35,\y);
  \node[draw=black!70, fill=white, line width=0.4pt, inner sep=0pt,
        minimum width=3.2mm, minimum height=2.8mm] at (7.15,\y) {};
}
\draw[key] (3.60,5.00) -- (3.60,3.92) -- (8.05,3.92);
\draw[key] (1.30,4.18) -- (1.30,2.78) -- (8.05,2.78);
\node[lbl, anchor=south west] at (4.50,3.95) {$\mathrm{Key}(M)$};
\node[lbl, anchor=south west] at (4.50,2.81) {$\mathrm{Key}(T)$};
\node[num] at (3.60,4.42) {5};
\node[num] at (1.30,3.42) {5};
\begin{scope}[yshift=7pt, xshift=10pt]
\node[box, fill=white, draw=black!55, minimum width=9.50cm,
      minimum height=3.75cm] at (4.9,-0.96) {};
\node[anchor=north west] at (0.43,0.90) {\textbf{Certificate Log}\ \ \scriptsize(newest first, one row per certificate)};
\node[lbl, anchor=north east, text=black!55] at (3.96,-2.53) {entries shown are illustrative};
\fill[blue!16] (0.43,-0.23) rectangle (9.13,0.13);
\fill[blue!7]  (0.43,-1.03) rectangle (9.13,-0.67);
\fill[blue!7]  (0.43,-1.83) rectangle (9.13,-1.47);
\node[hdr] at (0.48,0.35) {time};
\node[hdr] at (1.78,0.35) {owner};
\node[hdr] at (2.83,0.35) {model};
\node[hdr] at (4.13,0.35) {benchmark};
\node[recr, font=\scriptsize\itshape, text=black!55] at (6.58,0.35) {score};
\node[hdr] at (7.03,0.35) {report};
\node[rec]  at (0.48,-0.05) {$t_6$};
\node[rec]  at (1.78,-0.05) {A};
\node[rec]  at (2.83,-0.05) {$m_1$};
\node[rec]  at (4.13,-0.05) {$b_2$};
\node[recr] at (6.58,-0.05) {0.80};
\node[rec]  at (7.03,-0.05) {\texttt{e19b\ldots}};
\node[rec]  at (0.48,-0.45) {$t_5$};
\node[rec]  at (1.78,-0.45) {C};
\node[rec]  at (2.83,-0.45) {$m_3$};
\node[rec]  at (4.13,-0.45) {$b_3$};
\node[recr] at (6.58,-0.45) {0.20};
\node[rec]  at (7.03,-0.45) {\texttt{0a76\ldots}};
\node[rec]  at (0.48,-0.85) {$t_4$};
\node[rec]  at (1.78,-0.85) {A};
\node[rec]  at (2.83,-0.85) {$m_1$};
\node[rec]  at (4.13,-0.85) {$b_2$};
\node[recr] at (6.58,-0.85) {0.45};
\node[rec]  at (7.03,-0.85) {\texttt{55da\ldots}};
\node[rec]  at (0.48,-1.25) {$t_3$};
\node[rec]  at (1.78,-1.25) {B};
\node[rec]  at (2.83,-1.25) {$m_2$};
\node[rec]  at (4.13,-1.25) {$b_1$};
\node[recr] at (6.58,-1.25) {0.60};
\node[rec]  at (7.03,-1.25) {\texttt{3fe2\ldots}};
\node[rec]  at (0.48,-1.65) {$t_2$};
\node[rec]  at (1.78,-1.65) {A};
\node[rec]  at (2.83,-1.65) {$m_1$};
\node[rec]  at (4.13,-1.65) {$b_2$};
\node[recr] at (6.58,-1.65) {0.40};
\node[rec]  at (7.03,-1.65) {\texttt{b907\ldots}};
\node[rec]  at (0.48,-2.05) {$t_1$};
\node[rec]  at (1.78,-2.05) {A};
\node[rec]  at (2.83,-2.05) {$m_1$};
\node[rec]  at (4.13,-2.05) {$b_1$};
\node[recr] at (6.58,-2.05) {0.65};
\node[rec]  at (7.03,-2.05) {\texttt{8c41\ldots}};

\draw[draw=blue!55, line width=0.7pt] (9.28,-1.65) -- (9.28,-0.05);
\draw[draw=blue!55, line width=0.7pt] (9.13,-1.65) -- (9.28,-1.65);
\draw[draw=blue!55, line width=0.7pt] (9.13,-0.85) -- (9.28,-0.85);
\draw[draw=blue!55, line width=0.7pt] (9.13,-0.05) -- (9.28,-0.05);
\node[ours, fill=blue!4, minimum width=3.45cm, align=left,
      anchor=north west, inner sep=3pt] (verif) at (10.63,-0.19)
  {\textbf{Verifier} queries the log\\[1pt]
   \scriptsize $Q_1(S) = (2,\,3)$\\
   \scriptsize two earlier runs of $m_1$ on $b_2$,\\
   \scriptsize and three by owner A in the window};
\draw[fl, draw=blue!55] (9.28,-0.85) -- (verif.west);
\node[num] at (9.90,-0.82) {8};
\node[ourslbl, anchor=north west, align=left, text width=119pt] at (10.67,-1.75)
  {A verifier can run these queries over every past certificate, which exposes repeated attempts and benchmark saturation.};
\end{scope}
\node[box, fill=black!4, align=center, minimum width=2.0cm,
      minimum height=1.0cm] (wit) at (16.55,0.70)
  {\textbf{Witness}\\[-1pt]
   \scriptsize signs the new root only\\[-2pt]
   \scriptsize if entries were appended};
\draw[fl] (16.30,2.58) -- (16.30,1.20);
\draw[fl, densely dashed] (16.80,1.20) -- (16.80,2.58);
\node[lbl, anchor=east] at (16.24,1.40) {$H(c)$};
\node[lbl, anchor=north, align=center, font=\scriptsize\itshape, text=black!60] at (17.05,0.17) {both relayed by\\[-2pt]the model authority};
\node[lbl, anchor=west, align=left] at (16.86,1.62) {signed root,\\[-2pt]inclusion\\[-2pt]proof};
\node[num] at (16.30,1.90) {6};
\draw[fl] (cert.south) -- (15.425,1.60) -- (6.00,1.60) -- (6.00,0.40);
\node[num] at (15.425,1.88) {7};
\node[lbl, anchor=south, align=center] at (10.40,1.66)
  {only then is $c$ released and published as certificate $S$};
\end{tikzpicture}}
 \caption{Overview of \sysname. The test owner and the model owner commit
  their artifacts to the commitment log and give the model authority only
  ciphertext. Each owner checks the benchmark machine's attestation report
  before releasing its key to it, through the model authority, which
  cannot open it. The benchmark machine runs the model and the test
  owner's scoring code under least privilege, and releases the
  certificate only after a witness has signed a root of the certificate
  log that contains its hash. Because no result is visible before it is
  logged, a verifier can run stateful queries over every past
  certificate.}
  \label{fig:trustworthy-diagram}
\end{figure}

\sysname{} lets a model owner and a test owner run a benchmark on a
confidential virtual machine (CVM) operated by a model authority,
without either owner revealing its artifact to the other or to the model authority.
As in prior work, each owner releases its decryption key only after
checking the CVM's attestation report, and a certificate signed by the
hardware binds the result to its inputs.
Unlike prior work, every run is recorded in a public, append-only log
modeled on Certificate Transparency~\cite{rfc6962}, and the CVM releases
a result only after a commitment to it is on that log
(\S\ref{subsec:publishing}).
Figure~\ref{fig:trustworthy-diagram} shows the components and their
interactions.

\subsection{Components}
\label{subsec:components}

\bheading{Test owner and model owner.}
The test owner holds a benchmark and the model owner holds a model, and
neither will show its artifact to the other or to the model authority.
Each encrypts its artifact into a volume, commits to that volume on the
commitment log before any run uses it, and gives the model authority only
the ciphertext.
Each keeps its key and releases it only to a benchmark machine whose
attestation report shows the committed base image running over the
committed volumes (\S\ref{subsec:attest}).

\bheading{Model authority.}
The model authority builds the base image that the benchmark machine
boots, hosts the benchmark machine, and hosts both logs.
It also decides which model runs against which benchmark, and when.
The base image holds the operating system, the inference engine, and
the evaluation harness, and the model authority commits to it on the
commitment log just as the owners commit to their artifacts.
The base image is open source and designed to build
reproducibly~\cite{lamb2022reproducible}, so that a verifier can
rebuild it and arrive at the same root hash.

The base image also contains the \emph{criterion function}, a filter
that the model authority applies to the scoring function's output
before it is published.
Without such a filter, a model owner could learn a benchmark from the
detailed results of repeated
runs~\cite{blum2015ladder}, possibly under several
identities~\cite{douceur2002sybil}.
With it, a certificate carries a rounded score and nothing about
individual questions.

\sysname{} does not trust the model authority with either artifact or
with the record of results: it never holds an owner's key, and it
sees a result only after that result's hash is on the certificate
log.

\bheading{Benchmark machine.}
The benchmark machine is a CVM that boots the base image with the two
encrypted volumes attached. It is the only place where either artifact
exists in plaintext.
The inference engine runs under one unprivileged account that can read the
model weights; the test owner's scoring code runs under a second account
that can read the benchmark items but not the weights.
Neither account has a route out of the machine while it runs, and the
image has no login path through which the model authority could reach in
(\S\ref{subsec:least-privilege}).
After the run, the machine releases only the certificate, and only
once the certificate's hash is on the certificate log
(\S\ref{subsec:publishing}).

\bheading{Commitment log.}
The purpose of the commitment log is to have every party commit to
its artifact before a run starts.
The test owner, the model owner, and the model authority each record the
root hash of their artifact there (the owners also record a name by which
others can request it), and each signs its own entries with a key it
alone holds.
No party can therefore swap a model, a benchmark, or a base image after
seeing a result.
The log holds only digests, names, and signatures, never artifact bytes.

\bheading{Certificate log.}
The purpose of the certificate log is to keep a complete record of
results.
For every run, the hash of the certificate enters this log before the
benchmark machine releases the certificate itself
(\S\ref{subsec:publishing}).
The model authority therefore cannot see a score first and then
decide to leave it out.
The released certificate is stored next to its hash, so a hash with
no certificate next to it marks a result that the model authority
saw and withheld.
Nothing in the log is secret, so any verifier can download it in full
and run the queries of \S\ref{subsec:log-structure}.

\bheading{Witness.}
The witness keeps the model authority from changing a log after the
fact, whether by altering, deleting, or reordering its entries.
Both logs are Merkle trees~\cite{merkle1987signature}.
When the model authority adds an entry, it sends the witness the new
root of the tree together with a consistency
proof~\cite{rfc6962}, which shows that the new tree still contains
everything the old one did.
The witness checks the proof against the root it last signed, and
signs and timestamps the new root only if the proof holds.
It accepts a root only from the model authority that registered the
log.
The witness stores the latest signed root of each log and gives it to
any verifier.
One witness can serve many model authorities, each of which keeps
its own two logs.

\bheading{Verifier.}
A verifier is anyone who wants to check a published score.
It needs only public data: the two logs and the roots the witness
signed (\S\ref{subsec:verify}).

\subsection{Using the Certificate Log}
\label{subsec:log-structure}

We show how a verifier can use the certificate log.
We design three queries over the log, each aimed at one benchmark
gaming behavior: selective
reporting~\cite{singh2025leaderboard}, incomplete
coverage~\cite{liang2023holistic}, and benchmark
saturation~\cite{ott2022mapping, akhtar2026plateau}.

\begin{table}[!tbp]
\centering
\footnotesize
\begin{tabular}{@{}rlllrl@{}}
\toprule
\textbf{\#} & \textbf{Owner} & \textbf{Model} & \textbf{Benchmark} &
  \textbf{Score} & \textbf{Date} \\
\midrule
 1 & A & A-7B    & X & 0.65 & 03-02 \\
 2 & A & A-7B    & X & 0.70 & 03-02 \\
 3 & B & B-mini  & X & 0.70 & 03-05 \\
 4 & A & A-7B    & X & 0.65 & 03-06 \\
 5 & A & A-7B    & Y & 0.50 & 03-06 \\
 6 & C & C-8B    & X & 0.70 & 03-09 \\
 7 & A & A-7B    & X & 0.75 & 03-11 \\
 8 & B & B-mini  & Y & 0.45 & 03-12 \\
 9 & C & C-8B    & Y & 0.55 & 03-14 \\
10 & D & D-3B    & X & 0.70 & 03-15 \\
11 & C & C-8B    & Z & 0.60 & 03-17 \\
12 & B & B-mini  & X & 0.75 & 03-18 \\
\bottomrule
\end{tabular}
\caption{A synthetic trace of twelve certificates. Each row is one
certificate and the columns are the fields of $L$; rows are numbered in
the order the log appended them.}
\label{tab:log-trace}
\end{table}

We represent the certificate log as a sequence of rows, one per
released certificate, in the order the log appended them:
\[
  L \;=\; \bigl\langle\,(p_j,\,m_j,\,b_j,\,s_j,\,t_j)\,\bigr\rangle_{j=1}^{n}.
\]
In row $j$, $p_j$ is the model owner's registered key, $m_j$ the model
name, $b_j$ the benchmark name, $s_j$ the score, and $t_j$ the time at
which the witness signed the row into the log.
We write $L[\cdot]$ for the rows that match the fields and condition in
brackets.
Table~\ref{tab:log-trace} is a synthetic $L$ that we use to illustrate
each query.

\bheading{Selective reporting.}
Selective reporting is when a model owner scores a model many times
and reports only its best result~\cite{singh2025leaderboard}.
The certificate log can expose this, because every attempt is on the
log.
For the certificate $S$ in row $i$, the first query returns how many
times the same model was already scored on the same benchmark, and
how many runs the same owner placed on that benchmark in a window of
length $\Delta$, chosen by the verifier, ending at $t_i$:
\[
  Q_1(S) \;=\; \bigl(\,\lvert L[m,b,\,i'<i]\rvert,\;\;
                       \lvert L[p,b,\,t'\in(t_i-\Delta,t_i]]\rvert\,\bigr)
\]
In Table~\ref{tab:log-trace}, owner A reports 0.75 for A-7B on X
(row~7).
With $\Delta$ of ten days, $Q_1 = (3,4)$ for that row: the same model
had already scored 0.65, 0.70 and 0.65 on the same benchmark.
The reported score is therefore the best of four attempts, and not
the result of a single run.

\bheading{Incomplete coverage.}
Incomplete coverage is when a model is evaluated on only some
benchmarks~\cite{liang2023holistic}, or its owner highlights only the
ones it did well on~\cite{cheng2025benchmarking}.
The second query lists every benchmark a model has been scored on,
with the score, whether or not the owner reported it:
\[
  Q_2(m) \;=\; \{\,(b,s) \;:\; (p,m,b,s,t) \in L\,\}
\]
In Table~\ref{tab:log-trace}, the log holds three scores for C-8B:
0.70 on X, 0.55 on Y, and 0.60 on Z.
If the owner of C-8B reports only the 0.70 on X, a verifier can see
the two scores it left out, and can also see which benchmarks C-8B
never attempted.

\bheading{Benchmark saturation.}
A benchmark saturates when the best models reach scores near its
ceiling and it can no longer distinguish
them~\cite{ott2022mapping, akhtar2026plateau}.
The third query returns how many distinct models a benchmark has
scored and the set of their scores:
\[
  Q_3(b) \;=\; \bigl(\,\lvert\{m : L[m,b] \neq \emptyset\}\rvert,\;\;
                       \{\,s : (p,m,b,s,t) \in L\,\}\,\bigr)
\]
In Table~\ref{tab:log-trace}, X has scored four models across eight
runs, and every score lies between 0.65 and 0.75; Y has scored three
models, from 0.45 to 0.55.
A verifier can track how this range narrows over time to judge
whether a benchmark still separates models.

\section{Protocol and Security Analysis}
\label{sec:run}
\label{subsec:walkthrough}

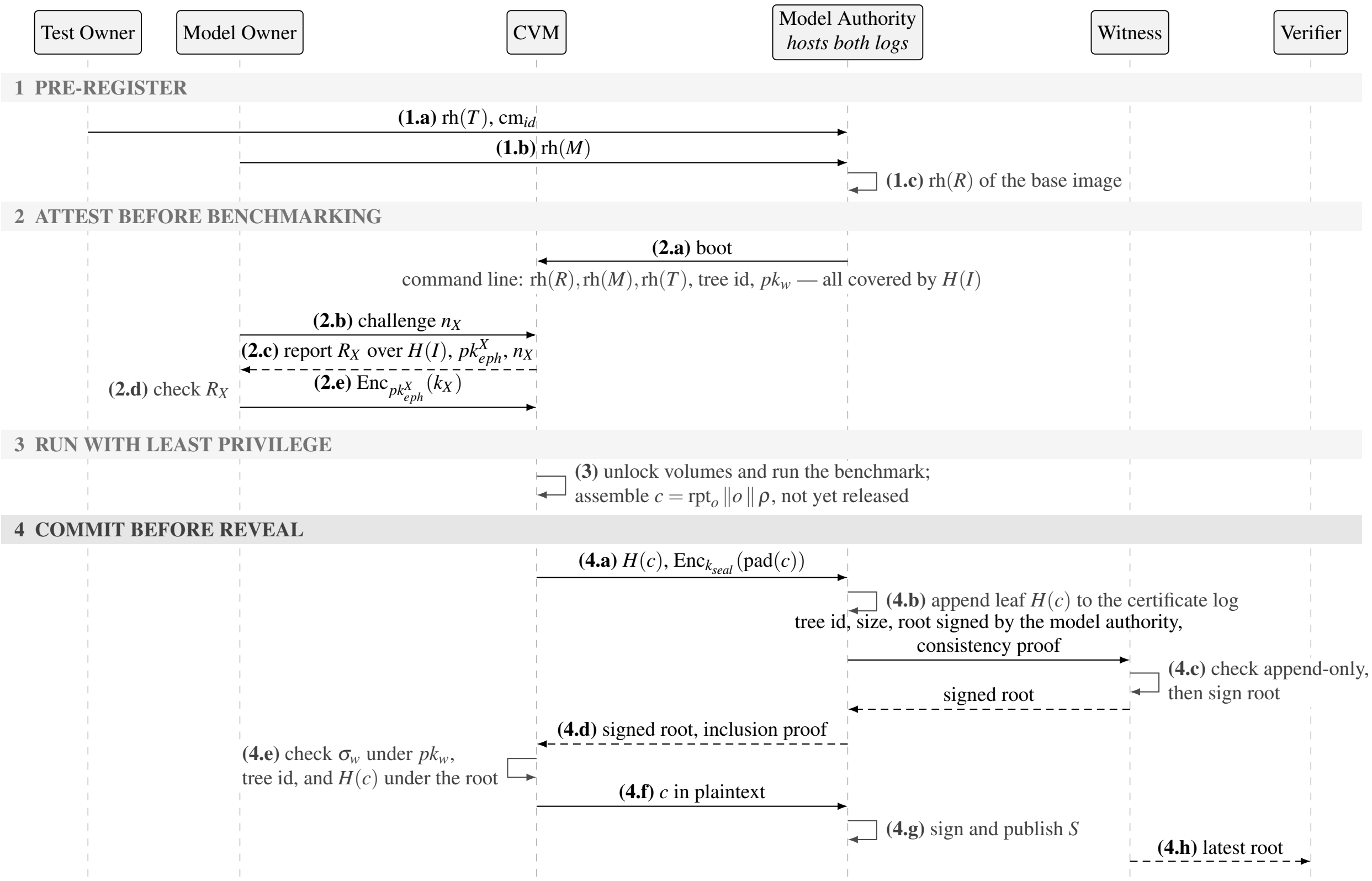
\begin{figure}[t]
  \centering
  \resizebox{\textwidth}{!}{\begin{tikzpicture}[
  x=1cm, y=1cm, font=\scriptsize,
  actor/.style ={draw, rounded corners=1.5pt, fill=black!5, align=center,
                 inner sep=2.5pt, minimum height=6mm, font=\scriptsize},
  life/.style  ={draw=black!35, dashed, line width=.3pt},
  msg/.style   ={-{Latex[length=1.4mm]}, line width=.45pt},
  ret/.style   ={-{Latex[length=1.4mm]}, line width=.45pt, densely dashed},
  self/.style  ={-{Latex[length=1.4mm]}, line width=.45pt, black!70},
  up/.style    ={font=\scriptsize, inner sep=1.2pt, anchor=south, midway, align=center},
  note/.style  ={font=\scriptsize, inner sep=1.2pt, align=left, black!75, fill=white},
  ph/.style    ={font=\scriptsize\bfseries, anchor=west, black!55},
  band/.style  ={fill=black!4, draw=none},
  key/.style   ={fill=black!10, draw=none},
]
\def\xTO{0.8} \def\xMO{2.9} \def\xC{7.0} \def\xMA{11.3} \def\xF{15.2} \def\xV{17.7}
\def\ytop{12.2}
\def\xL{-0.4} \def\xR{18.4}
\newcommand{\sn}[1]{\textbf{(#1)}\ }

\node[actor] at (\xTO,\ytop) {Test Owner};
\node[actor] at (\xMO,\ytop) {Model Owner};
\node[actor] at (\xC ,\ytop) {CVM};
\node[actor] at (\xMA,\ytop) {Model Authority\\\emph{hosts both logs}};
\node[actor] at (\xF ,\ytop) {Witness};
\node[actor] at (\xV ,\ytop) {Verifier};
\foreach \x in {\xTO,\xMO,\xC,\xMA,\xF,\xV} \draw[life] (\x,\ytop-0.38) -- (\x,0.45);

\fill[band] (\xL,11.24) rectangle (\xR,11.64);
\node[ph] at (\xL+0.05,11.44) {1\ \ PRE-REGISTER};
\draw[msg] (\xTO,10.82) -- (\xMA,10.82) node[up]{\sn{1.a}$\operatorname{rh}(T)$,\ $\operatorname{cm}_{id}$};
\draw[msg] (\xMO,10.40) -- (\xMA,10.40) node[up]{\sn{1.b}$\operatorname{rh}(M)$};
\draw[self] (\xMA,10.26) -- ++(0.4,0) -- ++(0,-0.24) -- ++(-0.4,0);
\node[note,anchor=west] at (\xMA+0.48,10.14) {\sn{1.c}$\operatorname{rh}(R)$ of the base image};

\fill[band] (\xL,9.46) rectangle (\xR,9.86);
\node[ph] at (\xL+0.05,9.66) {2\ \ ATTEST BEFORE BENCHMARKING};
\draw[msg] (\xMA,9.04) -- (\xC,9.04) node[up]{\sn{2.a}boot};
\node[note,anchor=north] at ({(\xC+\xMA)/2},8.96)
  {command line: $\operatorname{rh}(R),\operatorname{rh}(M),\operatorname{rh}(T)$, tree id, $pk_{w}$\
   --- all covered by $H(I)$};

\draw[msg] (\xMO,8.02) -- (\xC,8.02) node[up]{\sn{2.b}challenge $n_X$};
\draw[ret] (\xC,7.54) -- (\xMO,7.54) node[up]{\sn{2.c}report $R_X$ over $H(I)$, $pk^X_{eph}$, $n_X$};
\node[note,anchor=east] at (\xMO-0.08,7.26) {\sn{2.d}check $R_X$};
\draw[msg] (\xMO,7.02) -- (\xC,7.02) node[up]{\sn{2.e}$\mathrm{Enc}_{pk^X_{eph}}(k_X)$};

\fill[band] (\xL,6.31) rectangle (\xR,6.71);
\node[ph] at (\xL+0.05,6.51) {3\ \ RUN WITH LEAST PRIVILEGE};
\draw[self] (\xC,6.07) -- ++(0.4,0) -- ++(0,-0.26) -- ++(-0.4,0);
\node[note,anchor=west] at (\xC+0.48,5.94)
  {\sn{3}unlock volumes and run the benchmark;\\
   assemble $c=\operatorname{rpt}_o\concat o\concat\rho$, not yet released};

\fill[key] (\xL,5.13) rectangle (\xR,5.53);
\node[ph,black!75] at (\xL+0.05,5.33)
  {4\ \ COMMIT BEFORE REVEAL};

\draw[msg] (\xC,4.67) -- (\xMA,4.67)
  node[up]{\sn{4.a}$H(c)$,\ $\mathrm{Enc}_{k_{seal}}(\mathrm{pad}(c))$};

\draw[self] (\xMA,4.47) -- ++(0.4,0) -- ++(0,-0.26) -- ++(-0.4,0);
\node[note,anchor=west] at (\xMA+0.48,4.34) {\sn{4.b}append leaf $H(c)$ to the certificate log};
\draw[msg] (\xMA,3.53) -- (\xF,3.53)
  node[up]{tree id, size, root signed by the model authority,\\consistency proof};

\draw[self] (\xF,3.35) -- ++(0.4,0) -- ++(0,-0.26) -- ++(-0.4,0);
\node[note,anchor=west] at (\xF+0.48,3.22) {\sn{4.c}check append-only,\\then sign root};
\draw[ret] (\xF,2.85) -- (\xMA,2.85) node[up]{signed root};

\draw[ret] (\xMA,2.37) -- (\xC,2.37)
  node[up]{\sn{4.d}signed root, inclusion proof};

\draw[self] (\xC,2.17) -- ++(-0.4,0) -- ++(0,-0.26) -- ++(0.4,0);
\node[note,anchor=east] at (\xC-0.48,2.04)
  {\sn{4.e}check $\sigma_{w}$ under $pk_{w}$,\\ tree id, and $H(c)$ under the root};

\draw[msg] (\xC,1.51) -- (\xMA,1.51) node[up]{\sn{4.f}$c$ in plaintext};

\draw[self] (\xMA,1.31) -- ++(0.4,0) -- ++(0,-0.26) -- ++(-0.4,0);
\node[note,anchor=west] at (\xMA+0.48,1.18) {\sn{4.g}sign and publish $S$};

\draw[ret] (\xF,0.75) -- (\xV,0.75) node[up]{\sn{4.h}latest root};
\end{tikzpicture}}
  \caption[A benchmarking run.]{A benchmarking run in four steps.
  (1)~Pre-register: every party commits its artifact on the commitment log.
  (2)~Attest before benchmarking: each owner releases its key only to a CVM whose
  measurement it has checked. (3)~Run with least privilege: the model and
  the scoring code run under separate unprivileged accounts with no
  outbound network. (4)~Commit before reveal: the model authority holds
  only a hash and a ciphertext of the result until the CVM has verified
  that a root signed by the witness contains its hash (4.e).}
  \label{fig:sequence}
\end{figure}

This section presents the security analysis of \sysname{} by walking
through its protocol.
Figure~\ref{fig:sequence} shows a benchmarking run in four steps, each
named for the principle it enforces.
Each subsection below describes one step, and then the threats of
\S\ref{subsec:threat_model} that the step addresses.

\subsection{Pre-register (Step 1)}
\label{subsec:preregister}

Before a run, each party commits to its artifact on the commitment
log (Steps 1.a--1.c).
The test owner commits to the benchmark volume $T$, the model owner
to the model volume $M$, and the model authority to the base image
$R$.
A party commits by publishing a hash of its artifact and signing the
entry.
We write $\operatorname{rh}(T)$, $\operatorname{rh}(M)$, and
$\operatorname{rh}(R)$ for the three hashes.
Each is one short value computed over the whole volume, so any copy
of the volume can later be checked against it.

The two owners' volumes are hashed differently.
The benchmark is hashed in its encrypted form, so that the published
hash does not let anyone test a guess about its questions.
The weights are hashed in plaintext, so that anyone who later holds
the weights can recompute $\operatorname{rh}(M)$ and check which model
a certificate names.
The test owner also publishes the benchmark's name and a second
value, $\operatorname{cm}_{id}$, which commits to the benchmark's
questions without revealing them.
If the test owner later makes the benchmark public, anyone can check
the questions against $\operatorname{cm}_{id}$.

\bheading{Threats addressed.}
This step supports the faithfulness goal of
\S\ref{subsec:properties}: it keeps the model authority from
manipulating a score by changing what a run uses.
Every artifact is committed before the run, so no party can swap a
model, a benchmark, or a base image after seeing a score: the swap
would change a published value.
The scoring function is part of the benchmark volume, and the
criterion function (\S\ref{subsec:components}) is part of the base
image.
Committing to these two volumes therefore also commits to how a score
is computed and what is published.
The commitment $\operatorname{cm}_{id}$ reveals nothing about the
questions before they are made public, and the test owner cannot
later open it to a different benchmark
(\S\ref{subsec:assumptions}).

\subsection{Attest Before Benchmarking (Step 2)}
\label{subsec:attest}

A CVM measures the kernel command line it boots
with~\cite{qemu2024snpdirectboot}.
We use this to bind a run to its inputs.
The model authority boots the CVM (Step 2.a) with a command line that
carries the three committed hashes, $\operatorname{rh}(R)$,
$\operatorname{rh}(M)$ and $\operatorname{rh}(T)$, together with the
id of its certificate log (the tree id) and the public key of the
witness, $pk_w$.
The launch measurement, $H(I)$, therefore states which base image,
which volumes, and which witness this CVM was started with.
Inside the CVM, every block read from a volume is checked against
that volume's hash.

After the CVM boots, the test owner and the model owner each request
an attestation report from it, and verify the report before releasing
the key that decrypts their artifact (Steps 2.b--2.e).
Each request includes a fresh random value that the report has to
carry, so an old report cannot be reused.
An owner checks four things in the report.
The report is signed by a genuine AMD processor.
Debugging is disabled, since a debugger could read the CVM's memory.
The platform's firmware is up to date.
And the launch measurement $H(I)$ equals the value the owner computes
itself from the committed base image and the command line above.
The owner then sends its key, encrypted so that only this CVM can
read it.
The model authority hosts the CVM, but it takes no part in this
exchange and cannot read either key.

\bheading{Threats addressed.}
This step supports the faithfulness and confidentiality goals of
\S\ref{subsec:properties}.
For faithfulness, a CVM booted with a different base image, volume,
or witness key presents a measurement that neither owner accepts, so
a substitution is refused before any key is released, and not
detected afterwards.
The fresh random value in each request keeps the model authority
from replaying an old attestation report.
For confidentiality, the model authority hosts the CVM but never
receives either key, so it cannot read the benchmark or the weights.
The test owner releases its key only to a CVM it has verified, so the
model owner learns nothing about the benchmark beyond what the
published output reveals (\S\ref{subsec:least-privilege}).
An outside attacker cannot impersonate the CVM either.
The key that signs an attestation report never leaves the processor,
and only the attested CVM holds the private key that can decrypt a
released volume key.

\subsection{Run with Least Privilege (Step 3)}
\label{subsec:least-privilege}

Once both keys are released, the CVM runs the benchmark, and gives
each piece of code only the access it needs.
The CVM decrypts the two volumes and mounts them read-only.
The CVM runs the inference engine and the test owner's scoring
function
under two separate unprivileged accounts
(\S\ref{subsec:components}).
The inference engine's account can read the weights.
The scoring function's account can read the benchmark's questions but
not the weights.
While either is running, a firewall blocks all outbound network
traffic.
The CVM also recomputes $\operatorname{cm}_{id}$ from the benchmark
it mounted, so that the certificate records which benchmark was
actually used.

When the benchmark finishes, the criterion function builds the output
$o$ that will be published.
The criterion function keeps a fixed list of fields, rounds each
score to a grid of 0.05,
and drops every field that identifies a question.
The CVM adds the recomputed $\operatorname{cm}_{id}$ and a hash of the
weight file that the inference engine loaded.
The CVM then computes one value over the output, the three committed
hashes, and the fresh random values $n_M$ and $n_T$ that the two
owners sent in Step 2:
\[
  H_o = H\bigl(H(o) \concat \operatorname{rh}(R) \concat \operatorname{rh}(M)
    \concat \operatorname{rh}(T) \concat n_M \concat n_T\bigr).
\]
The CVM requests an attestation report $\operatorname{rpt}_o$ with
$H_o$ as its data, so the hardware's signature covers all of these
together.
The report, the output, and a random value $\rho$ form the
certificate body
$c = \operatorname{rpt}_o \concat o \concat \rho$.
The CVM does not release $c$ yet.
The firewall now opens, and only for the connection that Step 4
uses.

\bheading{Threats addressed.}
This step supports the confidentiality and faithfulness goals of
\S\ref{subsec:properties}.
For confidentiality, the scoring function runs under its own
account, one of the two above, which cannot read the weights and has
no route out of the CVM.
The only data that leaves the CVM is $o$, and the criterion function
decides what $o$ may contain.
The criterion function is part of the base image, so the test owner
does not control it.
The criterion function also limits what the model owner learns from
a published score.
A model owner could otherwise submit models that answer chosen
questions in chosen ways, and recover the benchmark from the detailed
results~\cite{blum2015ladder}.
Every such attempt is also recorded on the certificate log
(\S\ref{subsec:publishing}).
The model authority cannot read the running CVM either.
Memory encryption keeps the host out
(\S\ref{subsec:background-cvm}), and the base image closes every
login path, such as the serial console, remote login, and debug
shells.
If an image changes one of these settings, its measurement changes,
the attestation in Step 2 fails, and the benchmark does not run.

For faithfulness, recall that $H_o$ is the single value the hardware
signs at the end of the run.
$H_o$ binds the benchmark's output to the three committed artifacts
and
to both owners' random values.
A report over $H_o$ therefore cannot be presented as the result of a
different model, benchmark, or base image.
An old result also cannot be replayed as a new run: each owner
checks that the certificate carries its own random value, and any
verifier can check that no earlier certificate on the log carries the
same pair (\S\ref{subsec:verify}).

Unlike Step 2, this step does not rest on the hardware alone.
The hardware attests which image booted; the accounts and the
firewall are enforced by the kernel in that image.

\subsection{Commit Before Reveal (Step 4)}
\label{subsec:publishing}

The hardware's signature does not make the record of certificates
complete, so the CVM releases a certificate only after its hash is on
the certificate log.

The CVM first sends the model authority only the hash of the
certificate body, $H(c)$, together with an encrypted copy of $c$ that
the model authority cannot open (Step 4.a).
The copy is padded to a fixed length and encrypted under a key that
only a CVM with the same measurement on the same processor can
derive, so a CVM that crashes can be restarted and still release $c$.
The model authority appends $H(c)$ to the certificate log.
The model authority signs the new root of the log and sends the root
to the witness with a
consistency proof~\cite{rfc6962} (Step 4.b).
The witness checks the proof, signs the root together with the
current time, and returns its signature (Step 4.c).
The model authority passes the signed root to the CVM, with an
inclusion proof~\cite{rfc6962} showing that $H(c)$ is in the log
(Step 4.d).
The CVM checks the witness's signature against the public key $pk_w$
on its command line, checks that the root belongs to the log named on
its command line, and checks the inclusion proof (Step 4.e).
After all three checks pass, the CVM releases $c$ in plaintext
(Step 4.f).
The model authority signs $c$, and publishes $c$ with its signature
as the certificate $S$ (Step 4.g).

\bheading{Threats addressed.}
This step supports the completeness goal of
\S\ref{subsec:properties}, and completes the faithfulness goal.
For completeness, until Step 4.f the model authority holds only a
hash and a ciphertext, which reveal no information about the score.
A rounded score takes one of only a few values, so a hash of the
score alone could be reversed by trying each value.
$H(c)$ cannot be reversed this way, because $c$ also contains the
hardware's signature and the random value $\rho$.
The ciphertext has a fixed length, so its size reveals nothing
either.
The model authority therefore logs a result without knowing whether
the result is favorable.
Even after the model authority receives the plaintext $c$, it can
refuse to publish it.
The hash is already on the log by then, under a root the witness
signed, so the refusal is visible as a hash with no certificate.
One source of information remains outside the protocol.
The model authority hosts the CVM, so it can observe how long a run
takes, and the duration could hint at the score
(\S\ref{sec:limitation}).

The model authority also cannot alter, delete, or reorder an entry
once it is on the log.
The witness signs a new version of the log only after a consistency
proof shows that every earlier entry is still there, in the same
order.
The model authority also cannot claim to the CVM that it logged a
hash when it used a different log.
The id of the log and the witness's key are fixed on the command
line that the CVM booted with, and both are covered by $H(I)$
(Step 2).

The log also makes selective reporting by a model owner visible.
A model owner cannot read a private benchmark, so the only way to
score a model on it is a benchmarking run, and every run is recorded
on both logs under the model owner's registered key.
A model owner who tries many variants and reports only the best one
therefore leaves a record of every attempt, which any verifier can
count (\S\ref{subsec:log-structure}).
This does not restrict development, since a model owner can still
test as often as it likes on public data.
\S\ref{sec:limitation} discusses an owner that gives each variant a
new name.

For faithfulness, a certificate carries two signatures.
The hardware's signature covers $H_o$.
A verifier recomputes $H_o$ from the published output and the
committed hashes, and if the two values match, the output came from a
real benchmarking run over the committed artifacts.
The model authority's signature shows who published the certificate.
Forging a certificate would require forging both signatures, and the
hardware's signing key never leaves the processor.

\subsection{Verifying the Log}
\label{subsec:verify}

A verifier checks the certificate log in two parts.
First, the verifier checks that the log is complete.
The verifier fetches the latest signed root from the witness, and not
from the model authority (Step 4.h).
The verifier then downloads every entry and every certificate from
the model authority, recomputes the root, and checks that each
certificate matches its hash.
A dropped entry changes the root, a withheld certificate leaves a
hash with no certificate, and an altered certificate no longer
matches its hash.

Second, the verifier checks each certificate in four ways.
The hardware's signature on the attestation report has to verify up
to AMD's root.
The value $H_o$ in the report has to equal the one recomputed from
the output, the three hashes on the commitment log, and the two
owners' random values.
The measurement in the report has to equal the one derived from the
base image that the verifier rebuilds.
And no earlier certificate may carry the same pair of random values.

A certificate names its artifacts only by hash, so the owner, the
model name, and the benchmark name in a row of $L$
(\S\ref{subsec:log-structure}) come from the commitment-log entries
for those hashes.
Anyone who holds a released model can recompute
$\operatorname{rh}(M)$ from its weights, and so decide whether it is
the model a certificate names.
A benchmark is checked against $\operatorname{cm}_{id}$ once its test
owner makes it public.
Every value these checks need is published, and none has to be
requested from the model authority, which is the verifiability goal
of \S\ref{subsec:properties}.

\section{Evaluation}
\label{sec:eval}

We evaluate \sysname{} on three models and three benchmarks.
The models are Qwen2.5-7B-Instruct~\cite{yang2024qwen25},
Llama-3.1-8B-Instruct~\cite{grattafiori2024llama3} and
Mistral-7B-Instruct-v0.3~\cite{jiang2023mistral7b}.
All three are widely used open-weight models, each from a different
research lab.
We pick them to show that \sysname{} does not depend on one model
family.

The benchmarks are MMLU~\cite{hendrycks2021mmlu},
HumanEval~\cite{chen2021humaneval} and SWE-bench
Lite~\cite{jimenez2023swe}.
We pick them to demonstrate that \sysname{} can process different
types of benchmarks (Table~\ref{tab:eval-benchmarks}).
MMLU tests knowledge with multiple-choice questions, and grading
compares a letter.
HumanEval tests function-level coding, and grading executes the model's
code against unit tests.
SWE-bench tests repository-level bug fixing, and its reference
evaluator builds one Docker container per task.

In this evaluation, we want to demonstrate three properties.
\begin{itemize}[leftmargin=*,nosep]
\item \textbf{Consistent benchmarking code}
  (\S\ref{subsec:boardmodels}): the same benchmarking code runs
  different models and benchmarks, so a new benchmark does not replace
  it.
\item \textbf{Accuracy} (\S\ref{subsec:fidelity}): a model scores
  the same inside \sysname{} as on bare metal.
  All three models do, up to the 0.05 rounding of published scores.
\item \textbf{Performance overhead} (\S\ref{subsec:overhead}): the
  running time \sysname{} adds, and where it goes.
  It adds \EvalOverheadMinPct{}--\EvalOverheadMaxPct{}\%, most likely
  due to our CPU-only inference.
\end{itemize}

\begin{table}[t]
\centering
\footnotesize
\setlength{\tabcolsep}{4pt}
\newcolumntype{B}{>{\raggedright\arraybackslash}p{0.215\tabw}}
\begin{tabular}{@{}lBBB@{}}
\toprule
 & \textbf{MMLU} & \textbf{HumanEval} & \textbf{SWE-bench Lite} \\
\midrule
Grading &
  compares a letter &
  runs the model's code against unit tests &
  runs a repository's test suite \\
\addlinespace
Scoring function & 92 lines & 691 lines & \SweAdaptLoc{} lines \\
\bottomrule
\end{tabular}
\caption{The three benchmarks, by what grading an answer requires
  and the size of the scoring function the test owner supplies.}
\label{tab:eval-benchmarks}
\end{table}

\subsection{Experimental Setup}
\label{subsec:setup}

We run every measurement on Dell PowerEdge R6525 nodes at
CloudLab's Clemson cluster, each with two AMD EPYC 7543 processors,
SEV-SNP enabled in firmware, and no GPU.
Inference uses llama.cpp with 4-bit quantized weights and 32 threads.
The CVM has \SweCvmVcpus{} vCPUs.

Each configuration runs once inside \sysname{} and once on bare
metal on the same node.
The two sides run byte-identical inference binaries and stage into the
same 16\,GiB in-memory filesystem.
We repeat each configuration \CampN{} times per side.
A running time is the mean over those rounds, and overhead is how much
longer the CVM mean is than the bare-metal mean.
Running times exclude boot, attestation and publishing, which add a
fixed \CampFixedS{}\,s to a \sysname{} run.

To simulate the test owner, the model owner and the model authority
on one machine, we
set up three actors as separate operating-system accounts,
each holding its own signing key in its own keystore.
Each actor signs its log entries from its own account.
An actor that tries to sign an entry under another actor's name
cannot read that actor's key, and the write fails.

\subsection{Consistent Benchmarking Code}
\label{subsec:boardmodels}
\label{subsec:complex}

\sysname{} commits the hash of its benchmarking code to the
commitment log before a run, so a verifier can check which code
produced a score.
A verifier who relies on a certificate still has to review that code,
and review it again every time it changes.
We therefore keep the benchmarking code independent of any one
benchmark.
\sysname{} provides a standard interface, and the test owner submits its
grading logic through that interface as a scoring function.
The scoring function receives only the answers the model generated.
It runs with no network and no root, and it can neither read nor
change the weights or anything else outside its own benchmark.
Writing the scoring function is a one-time effort for each benchmark:
92 lines for MMLU and 691 lines for HumanEval.

\bheading{SWE-bench and Docker.}
SWE-bench's reference evaluator runs every task in its own Docker
container.
Docker needs root to mount filesystems and configure the network, and
\sysname{} gives the scoring function none of these privileges.
SWE-bench was not designed to run in a restricted execution
environment.
We therefore translate each container into a Python virtual
environment, which needs no such privilege.
This translation is the SWE-bench scoring function: \SweAdaptLoc{}
lines, of which \SweHarnessVendoredLoc{} are copied from the reference
evaluator.

Some tasks do not survive the translation.
We remove the tasks whose environments still need root and the tasks
that need a Python version too old to obtain.
This leaves \SweN{} of SWE-bench Lite's \SweLite{} tasks.
We leave to future work a SWE-bench that runs in full inside a
restricted execution environment.

We verify that the translation is consistent with SWE-bench's
original grading.
We give our scoring function SWE-bench's official answer for every
task, and it passes them.
We also give it an incorrect answer, an empty patch, and it fails
every task.
At most three official answers fail in a round, for reasons
independent of our scoring function.
Two of these tasks have tests that fail intermittently, which other
users of the benchmark have reported~\cite{swebench167}.
The third task's recipe declares an incomplete Python version, so it
installs a newer interpreter whose HTML parser has since
changed~\cite{cpython102555}.

\subsection{Accuracy}
\label{subsec:fidelity}

\begin{table}[t]
\centering
\footnotesize
\setlength{\tabcolsep}{0pt}
\begin{tabular*}{\tabw}{@{\extracolsep{\fill}}lcccccc@{}}
\toprule
 & \multicolumn{2}{c}{\textbf{MMLU}} &
   \multicolumn{2}{c}{\textbf{HumanEval}} &
   \multicolumn{2}{c}{\textbf{SWE-bench}} \\
\cmidrule{2-3}\cmidrule{4-5}\cmidrule{6-7}
\textbf{Model} & Bare & CVM & Bare & CVM & Bare & CVM \\
\midrule
Qwen2.5-7B   & \MmluQwenBareTwo{}    & \MmluQwenCert{} &
  \HevalQwenBareTwo{}    & \HevalQwenCert{} &
  \SweQwenRes{}$^\dagger$ & \SweCvmPredRes{}$^\dagger$ \\
Llama-3.1-8B & \MmluLlamaBareTwo{}   & \MmluLlamaCert{} &
  \HevalLlamaBareTwo{}   & \HevalLlamaCert{} &
  \SweLlamaResPinnedHost{} & \SweCvmLlamaRes{} \\
Mistral-7B   & \MmluMistralBareTwo{} & \MmluMistralCert{} &
  \HevalMistralBareTwo{} & \HevalMistralCert{} & -- & -- \\
\bottomrule
\end{tabular*}
\caption{Scores on bare metal and inside the CVM.
  MMLU and HumanEval: accuracy; the CVM publishes it rounded to the
  nearest 0.05.
  SWE-bench: tasks resolved, of \SweN{}.
  $^\dagger$Qwen2.5-Coder-7B.}
\label{tab:eval-scores}
\end{table}

Table~\ref{tab:eval-scores} shows that every model scores the
same inside the CVM as on bare metal.
The published scores have passed through the criterion function, the
model authority's filter that keeps a published result from revealing the
benchmark's questions.
It rounds each accuracy to the nearest 0.05, so a CVM score can differ
from the bare-metal score by a small amount, always below 0.05.
SWE-bench shows no difference.

We also ran Mistral-7B on SWE-bench.
It did not produce a patch in our CPU-only environment, so we do not
include its results.
For Qwen we use the code-tuned variant
Qwen2.5-Coder-7B-Instruct~\cite{hui2024qwen25coder} on this
benchmark.

The low SWE-bench resolve rates in Table~\ref{tab:eval-scores},
\SweQwenResPct{}\% and \SweLlamaResCampPct{}\% of \SweN{} tasks, follow
from our experimental setup.
Our CPU-only node limits us to models of 7 to 8 billion parameters,
and each model generates its patch in a single pass.
As a rough reference, the SWE-bench Lite leaderboard lists a baseline
that also generates in a single pass, with a 7-billion-parameter model
fine-tuned for the benchmark, and it resolves
1.33\% of all \SweLite{} tasks~\cite{swebenchlite}.
That baseline covers \SweLite{} tasks and ours \SweN{}, so the two
rates are not directly comparable.
It does indicate that the low rates come from the setting and not from
our machines.

\subsection{Performance Overhead}
\label{subsec:overhead}

\begin{table}[t]
\centering
\footnotesize
\setlength{\tabcolsep}{0pt}
\begin{tabular*}{\tabw}{@{\extracolsep{\fill}}lccc@{}}
\toprule
\textbf{Model} & \textbf{MMLU} & \textbf{HumanEval} &
  \textbf{SWE-bench} \\
\midrule
Qwen2.5-7B   & \MmluQwenPct{}\%    & \HevalQwenPct{}\%    &
  \SweTotQwenPct{}\%$^\dagger$ \\
Llama-3.1-8B & \MmluLlamaPct{}\%   & \HevalLlamaPct{}\%   &
  \SweTotLlamaPct{}\% \\
Mistral-7B   & \MmluMistralPct{}\% & \HevalMistralPct{}\% & -- \\
\bottomrule
\end{tabular*}
\caption{Running-time overhead of the CVM over bare metal on the
  same node.
  Each cell compares means over \CampN{} rounds.
  $^\dagger$Qwen2.5-Coder-7B.}
\label{tab:eval-overhead}
\end{table}

\begin{table}[t]
\centering
\footnotesize
\setlength{\tabcolsep}{0pt}
\begin{tabular*}{\tabw}{@{\extracolsep{\fill}}lcc@{}}
\toprule
\textbf{Tokens generated} & \textbf{Qwen2.5-Coder-7B} &
  \textbf{Llama-3.1-8B} \\
\midrule
Under 150  & \SweLenQwenShareA{}\% & \SweLenLlamaShareA{}\% \\
150 to 600 & \SweLenQwenShareB{}\% & \SweLenLlamaShareB{}\% \\
Over 600   & \SweLenQwenShareC{}\% & \SweLenLlamaShareC{}\% \\
\bottomrule
\end{tabular*}
\caption{Fraction of inference time spent generating tokens on
  SWE-bench, with tasks grouped by output length.}
\label{tab:eval-swe-length}
\end{table}

Table~\ref{tab:eval-overhead} shows the running-time overhead of
the CVM, between \EvalOverheadMinPct{}\% and \EvalOverheadMaxPct{}\%.
MMLU and SWE-bench pay about 8 to 11\%, and HumanEval pays about 31\%.
For scale, the Qwen HumanEval run takes \HevalQwenBareS{}\,s on bare
metal and \HevalQwenCvmS{}\,s in the CVM.

\bheading{Where the overhead comes from.}
We run inference on CPU, and generating a token reads the full
set of model weights from memory.
A CVM encrypts and decrypts memory on every access.
The overhead should therefore grow with the share of a run that is
spent generating tokens.
An MMLU answer is \TokMmluGen{} tokens, so generation takes
\GenShareMmluPct{}\% of inference time.
On HumanEval it takes \GenShareHevalPct{}\%.

Table~\ref{tab:eval-swe-length} supports this within SWE-bench,
whose tasks generate between 26 and 3{,}072 tokens.
The longer the output, the more of a task's time goes to generation.
The overhead follows: the shortest group pays about
\SweShortGenPct{}\% and the longest about \SweLongGenPct{}\%, for both
models.
HumanEval spends \GenShareHevalPct{}\% of its inference time generating,
the most of the three benchmarks, and pays the highest overhead.
These measurements do not isolate the exact cause, but they point to
token generation.

The overhead therefore most likely comes from running inference
on CPU inside the CVM.
A CVM can instead attach a confidential GPU, and a benchmark study of
one reports below 7\% overhead for most typical LLM
queries~\cite{zhu2024hoppercc}.
We leave running \sysname{} on a confidential GPU to future work.
Benchmarking is also an offline job, not a user-facing service.

\section{Discussion and Limitations}
\label{sec:limitation}

\bheading{Model identity.}
\sysname{} identifies a model by a hash over its weights and
configuration.
\sysname{} asks the model owner to sort the weights in a fixed order,
so two copies of the same model give the same hash.
Two different hashes do not say whether their models are near copies
or unrelated.
Prior work has approached this problem, but it still requires someone
to hold the weights or to query the
model~\cite{zeng2024huref,nikolic2025provenance}.
Equal weights also do not guarantee equal behavior once a model is
served, because production inference is not
deterministic~\cite{cai2025substitution}.
This limit of a hash as an identity causes two problems.

The first problem is that a model owner can hide repeated runs.
An owner who scores twenty slightly different variants and releases the
best one gets twenty different hashes, and can give each a fresh name.
The per-model count of $Q_1$ (\S\ref{subsec:log-structure}) then reads
zero for every variant, and the log cannot group them, because it
holds hashes and not weights.
\sysname{} falls back on the owner's identity.
Every commitment entry is signed with the owner's registered key $p$,
so the per-owner count still shows all twenty runs.
A verifier can see that one owner made many similar runs in a short
time, most of them on weights that were never released.
\sysname{} also ties an owner's registration to a domain or a publicly
known entity, so an owner cannot register a new account for each
variant.
This mitigates the problem and does not resolve it.
A count cannot tell cherry-picking from honest development, so an
owner who tests many checkpoints for legitimate reasons looks the
same on the log.

The second problem is that a certificate is checkable only once
the weights are public.
A certificate names the model by its hash, and a user checks that name
by recomputing the hash from the weights it downloads
(\S\ref{subsec:verify}).
Until the owner releases the weights, a certificate says that some
committed volume earned the score, and no one outside the CVM can tell
which model that volume holds.
An owner could then certify one model and serve another.
Such deviations are observed today: in one study, 11 of 31 commercial
API endpoints serving Llama models produced outputs that differed from
those of the released weights~\cite{gao2025equality}.
\sysname{} therefore keeps the weights confidential only while the
evaluation runs, and targets open-weight models, as are all three
models in \S\ref{sec:eval}.

This requirement could be lifted if a model with closed weights
could prove its identity.
Recent work prototypes such a proof~\cite{anthropic2026provable}.
The owner publishes a commitment to its weights, and can later
produce, for a given prompt and response, a cryptographic proof that
the committed model generated it.
A user can then check that a response comes from the certified model
without seeing the weights.
We leave combining \sysname{} with such a proof to future work.

\bheading{Aborted runs.}
The model authority can stop a run before its result is logged, and
such a run leaves no entry on the certificate log.
This does not let it hide a score it has seen, because it learns
nothing about the score before the score's hash is on the log.
It can still observe how long a run takes, which could hint at the
score.
A CVM that holds every result until a fixed deadline would remove
that hint, and we leave it to future work.

\section{Related Work}
\label{sec:related}

\bheading{Trustworthy benchmarking.}
The closest work to \sysname{} is Attestable
Audits~\cite{schnabl2025attestable} and Double Blind
Evals~\cite{trask2026dbe}.
Both run a benchmark inside a trusted execution environment, so that
the model owner and the test owner do not read each other's artifact.
Each party, and in Attestable Audits any third party, can check the
run against a hardware attestation.
\sysname{} differs in two ways.
First, a user can verify the benchmarking code that produced a score.
Double Blind Evals states that the builds of its guest image are not
independently reproducible, because they take private signing keys as
inputs.
Its design keeps the cloud provider in the verification path and
trusts it, where \sysname{} does not trust the party that runs the
benchmark.
Second, \sysname{} prevents any party from hiding a score.
Double Blind Evals releases a result only to the two parties and
keeps no public log.
Attestable Audits publishes each result to a transparency log, but
its design does not guarantee that every result reaches the log.

Another line of work supports trustworthy benchmarking with
cryptographic proofs.
The model owner publishes a commitment to its weights.
It then attaches a zero-knowledge proof to each inference output.
A verifier checks that the output came from the committed weights,
without seeing the weights.
Early systems prove single inferences of vision
models~\cite{liu2021zkcnn, kang2022scaling}.
South et al.~\cite{south2024verifiable} prove every answer a model
gives on a benchmark and combine those proofs into one proof of the
score.
However, the main obstacle for this line is running time.
The most recent system, on a 400-billion-parameter model, runs 70 to
95 times slower than the same model without the
proof~\cite{anthropic2026provable}.

\bheading{Detecting benchmark gaming.}
This line of work tries to detect benchmark gaming by studying the
scores that have been published.
One problem is selective reporting, where an owner scores many
variants of a model and reports only the best.
Singh et al.~\cite{singh2025leaderboard} find that one provider
tested 27 private variants on a public leaderboard before a single
release, with the leaderboard's permission.
With \sysname{}, each of these private runs would appear on the log.

A second problem is benchmark saturation.
A benchmark saturates when the best models score so close to each
other, or to the ceiling, that it no longer separates them.
Tracking published scores over time can detect saturation, as a study
of 3{,}765 benchmarks shows~\cite{ott2022mapping}, and a later study
measures it on 60 LLM benchmarks~\cite{akhtar2026plateau}.
Another kind of study writes new questions that match a benchmark's
style and difficulty, and tests whether a model's score drops on
them~\cite{zhang2024gsm1k}.
The log of \sysname{} would make such tracking more accurate, because
it also holds the scores that were never reported.

The last problem is that models are not tested against the same
standards.
Liang et al.~\cite{liang2023holistic} define a common set of
scenarios and seven metrics, among them accuracy, robustness,
fairness and toxicity.
From prior published work, they find that a model had on average been
evaluated on only 17.9\% of their 16 core scenarios.
To complete their study, they ran 30 models on 42 scenarios
themselves.
With the log of \sysname{}, such a study could read the runs that
were made and never published, without repeating them.

\bheading{Machine learning in confidential VMs.}
Many researchers study the performance bottlenecks of machine
learning workloads in a confidential VM.
Misono et al.~\cite{misono2024cvm} compare AMD SEV-SNP and Intel TDX
and trace the slowdown mainly to memory encryption for compute-bound
workloads and to bounce buffers for I/O-heavy ones.
Chrapek et al.~\cite{chrapek2025confidential} run full LLM inference
in Intel CPU TEEs and find that memory encryption is a major source
of the overhead.
They keep the throughput overhead under 10\% with a tuned setup: the processor's matrix
instructions, large memory pages, and a single socket.

A confidential GPU extends the protection of the CVM to an
accelerator.
The GPU isolates its memory from the host and encrypts the PCIe
traffic between the CVM and the GPU~\cite{nvidia2023h100cc}.
The model then computes on the GPU, and the added cost falls mainly
on the PCIe transfers between the CPU and the
GPU~\cite{zhu2024hoppercc}.
Studies of LLM inference on such a GPU report a throughput overhead
of 4 to 8\%~\cite{chrapek2025confidential} and below 7\% for most
typical queries~\cite{zhu2024hoppercc}.
This line of work continues to improve the performance of machine
learning workloads in confidential VMs, which benefits \sysname{}.

\section{Conclusion}
\label{sec:conclusion}

We presented \sysname{}, a system that lets a model owner publish a
benchmark score the public can verify without rerunning the
evaluation.
\sysname{} differs from prior work in two ways: a user can verify the
benchmarking code that produced a score, and a complete log keeps any
score from being hidden.
The same log gives researchers a complete record for detecting
benchmark gaming.
We evaluated \sysname{} on three models and three benchmarks.
We observed no change in benchmarking scores, and a runtime overhead
of \EvalOverheadMinPct{}--\EvalOverheadMaxPct{}\%, most likely due to
our CPU-only inference.
In future work, we plan to run \sysname{} on a confidential GPU and to
support models whose weights are never released.

\bibliographystyle{IEEEtran}
\bibliography{ref}

\end{document}